%% file: main.tex
\documentclass[conference,9pt]{IEEEtran}

\usepackage{cite}
\usepackage{amsmath,amssymb,amsfonts}
\usepackage{graphicx}
\usepackage{booktabs}
\usepackage{multirow}
\usepackage{array}
\usepackage{textcomp}
\usepackage{xcolor}

\usepackage[hidelinks]{hyperref}

\graphicspath{{figures/}}

\newcommand{\name}{\mbox{PIMeval-Area}}

\begin{document}

\title{\name: Compositional Area Modeling\\
for DRAM-Based Processing-in-Memory}

\author{
\IEEEauthorblockN{Deyuan Guo}
\IEEEauthorblockA{University of Virginia\\
Charlottesville, VA, USA\\
dg7vp@virginia.edu}
\and
\IEEEauthorblockN{Ashish Venkat}
\IEEEauthorblockA{University of Virginia\\
Charlottesville, VA, USA\\
venkat@virginia.edu}
\and
\IEEEauthorblockN{Kevin Skadron}
\IEEEauthorblockA{University of Virginia\\
Charlottesville, VA, USA\\
skadron@virginia.edu}
}

\maketitle
\pagestyle{plain}
\thispagestyle{plain}

\input{sections/00-abstract}


\input{sections/01-introduction}
\input{sections/02-background}
\input{sections/03-methodology}
\input{sections/04-results}
\input{sections/05-discussion}
\input{sections/99-conclusion}

\section*{Acknowledgment}
This work was supported in part by PRISM, one of seven centers in JUMP 2.0,
an SRC program sponsored by DARPA and the NSF under grant PPoSS-2217071.
We used LLM assistance (Claude Opus and GPT Sol) to write the Python
source code of several figures and parts of the source code implementation
from the authors' detailed specifications, and to polish the writing.
All data, results, and contributions are from the authors, who take full
responsibility for the content of this paper.

\bibliographystyle{IEEEtran}
\bibliography{references}

\end{document}

%% file: sections/00-abstract.tex
\begin{abstract}
Published DRAM processing-in-memory (PIM) designs add different hardware,
from modified sense amplifiers to bit-level logic and bit-parallel ALUs, and
report its area under different DRAM setups, estimation methods, and
assumptions, so their values cannot be compared directly.
We present \name{}, a first-order cost-modeling framework that estimates the
area of this hardware under consistent assumptions.
\name{} counts the transistors of the added PIM components, composes them by
replication across bitlines, subarrays, and banks, and converts the total to
normalized area with an explicit logic transistor to memory cell area factor.
The estimates support relative comparison rather than prediction of die area.
Applied to representative designs, \name{} shows that the subarray shape and
the replication level of the added hardware strongly affect its area cost.
With a separate INT8 latency model, \name{} enables area--performance design
space exploration across subarray-level parallelism and vector length.
\name{} is available at \url{https://github.com/UVA-LavaLab/PIMeval-Area}.
\end{abstract}

%% file: sections/01-introduction.tex
\section{Introduction}
\label{sec:introduction}

Processing-in-memory (PIM) has been widely studied as an approach to the
memory wall~\cite{wulf1995hitting}, because it exploits the internal bandwidth
and parallelism of DRAM.
Published DRAM PIM designs differ in data layout, computing mechanism, and
integration level.
A vertical (V) layout stores the bits of each element along one bitline for
bit-serial computation, whereas a horizontal (H) layout stores them across
adjacent bitlines for bit-parallel computation.
Some designs compute through multi-row activation and sense-amplifier
behavior~\cite{seshadri2017ambit,hajinazar2021simdram,angizi2019redram,zhou2022flexidram},
while others add digital logic at each bitline, in each subarray, or in each
bank~\cite{li2017drisa,finkbeiner2017memory,siddique2024architectural,lenjani2020fulcrum,he2020newton,kim2021aquabolt,lee20221ynm,devic2022pim}.
The integration level determines replication.
A per-bitline unit is replicated on each of the thousands of bitlines in a
subarray, whereas a subarray- or bank-level unit is instantiated once and
shared by all of them.

Added logic reduces memory density and raises the cost per bit, so area
overhead is a central PIM evaluation metric.
However, published area overheads cannot be compared directly.
Each study uses its own DRAM organization and technology assumptions, and
estimation methods range from circuit analysis to CACTI
models and logic
synthesis~\cite{li2017drisa,lenjani2020fulcrum,angizi2019redram,siddique2024architectural,tarjan2006cacti,thoziyoor2008cacti,muralimanohar2009cacti}.
A difference between reported values may therefore reflect the evaluation
setup as much as the cost of the added hardware.
A physically exact comparison is impractical for architecture research.
Publications omit some implementation details, DRAM design kits are not
public, and carrying each design through full physical design requires
extensive effort.
DRAM processes can offer as few as three metal layers~\cite{li2017drisa}, and
prior work has reported large area growth for logic in a DRAM
process~\cite{kim1999assessing}.
Architectural studies therefore need a first-order area estimate that is
consistent across designs and avoids physical design.

We present \name{}, a first-order area cost-modeling framework that supports
area--performance design space exploration of DRAM PIM.
PIM designs add hardware for different operators, from modified sense
amplifiers for multi-row activation and bit-level Boolean logic to the
bit-parallel ALUs of Fulcrum and bank-level designs, and \name{} models the
area of this hardware in one consistent framework.
\name{} counts the transistors of major PIM components through RTL
synthesis, circuit schematics, or SRAM bit counts, and excludes
control logic and other support hardware that publications do not detail.
It composes these counts according to replication and sharing across
bitlines, subarrays, and banks, converts the total to normalized area with an
explicit logic transistor to memory cell area factor~\(n\), and reports the
overhead relative to a subarray, bank, or die.
We evaluate \(n\) from 20 to 40, with a default of 30 informed by discussion with an
industry expert.
An optional two-tier setting assigns a separate factor to subarray- and
bank-level logic outside the sense-amplifier region.
The estimates support relative comparison under shared assumptions, not
prediction of die area, and can serve as a reference for architecture, circuit, and
layout studies.
\name{} is designed for use with the PIMeval
simulator~\cite{siddique2024architectural}, which models the performance of
DRAM PIM architectures, but it does not depend on PIMeval.
It takes its own PIM configurations and component RTL as input.
In this paper, PIMeval runs only the microprograms of the INT8 latency model
and does not affect the area estimates.
\name{} is available at \url{https://github.com/UVA-LavaLab/PIMeval-Area}.
Our microprograms will be open-sourced upon publication.

We apply \name{} to representative DRAM PIM designs, reconstructed from their
publications under documented assumptions, on their published setups and on a
common subarray of 1,024 rows and 8,192 bitlines.
We use INT8 vector addition and multiplication as representative operations,
motivated in part by LLM quantization methods that use integer weights and
activations of 8 bits or
fewer~\cite{xiao2023smoothquant,ashkboos2024quarot,lin2025qserve}.
The area model covers a variety of PIM architectures and is easily extended to new designs. The paired latency model, 
with general timing parameters, runs INT8 addition and multiplication
microprograms and behavioral models verified over all possible inputs, and is also easily extensible to further data types and operations.
Overall area overhead is quite sensitive to subarray structure: at a fixed bitline count, increasing the subarray from 256 to 1,024 rows
reduces the estimated subarray-level overhead of the same DRISA NOR hardware
from 106\% to 27\% at \(n = 20\).
\mbox{DRAM-AP}, which replicates a 262-transistor unit on each of the 8,192 bitlines,
has the lowest INT8 multiplication latency at full subarray
utilization, with 7.14 times the baseline subarray area at \(n = 30\).
BankLevel shares its logic across the bank and reaches 1.90 times
\mbox{DRAM-AP's} latency at 1.55 times the baseline area.
Under ideal subarray-level parallelism (SALP)~\cite{kim2012case},
subarray-level designs trade off added area against latency, and low-area
bit-serial designs based on row activation or sense amplifiers achieve high
performance per area at high SALP.
Short vectors instead favor H-layout designs, because V-layout designs underuse
their bitline parallelism.

This paper makes three contributions.
\begin{itemize}
    \item \name{}, a first-order area cost-modeling framework for DRAM PIM that
    composes component transistor counts by replication and sharing and
    converts them to normalized area with explicit, adjustable parameters.
    \item An area cost analysis of representative DRAM PIM designs on a
    consistent baseline, which supports what-if analysis and sweeps of
    parameters such as subarray shape, SALP, and the area factor.
    \item An INT8 area--performance design space exploration on a common
    subarray that shows how memory organization, replication, SALP, and vector
    length shape area cost and latency.
\end{itemize}

%% file: sections/02-background.tex
\section{Background and Motivation}
\label{sec:background}

\begin{figure}[t]
\centering
\includegraphics[width=0.88\columnwidth]{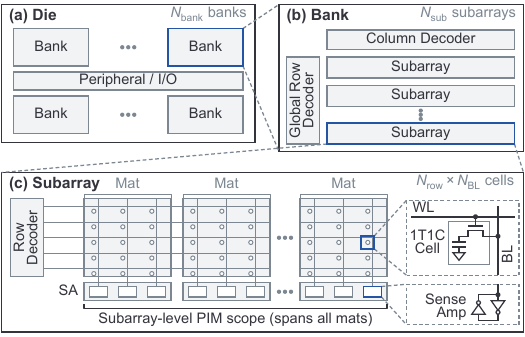}
\caption{Planar DRAM hierarchy at the die, bank, and subarray levels, which sets the replication granularity used by \name. A subarray comprises a local row decoder, a sense-amplifier stripe, and several mats of memory cells, such as 1T1C cells. Subarray-level PIM hardware spans all mats. Counts are illustrative. The figure does not show the open-bitline sharing of sense-amplifier stripes between adjacent arrays.}
\label{fig:hierarchy}
\end{figure}

\textbf{DRAM hierarchy.}
\name{} models the area of PIM hardware within one DRAM die
(Figure~\ref{fig:hierarchy}).
A die contains banks and peripheral logic, and each bank contains subarrays.
Each subarray has a row decoder and mats that contain wordlines, bitlines
(BLs), sense amplifiers, and 1T1C cells.
\emph{Per-bitline} hardware is replicated on every bitline across all mats,
whereas hardware above the subarray is counted once per bank or die.

\textbf{PIM hardware within a subarray.}
Designs that compute through multi-row activation require moderate
modifications of the local row
decoder~\cite{seshadri2017ambit,xin2020elp2im,angizi2019redram,zhou2022flexidram},
and SIMDRAM adds dual-contact-cell (DCC) rows~\cite{hajinazar2021simdram}.
ReDRAM and FlexiDRAM also enhance each sense amplifier with logic based on
voltage transfer characteristics (VTC)~\cite{angizi2019redram,zhou2022flexidram}.
Other designs attach digital logic to the sense amplifier of each bitline,
such as the DRAM-AP logic unit, the DRISA latches and logic gates, and the
Fulcrum walkers~\cite{siddique2024architectural,li2017drisa,lenjani2020fulcrum}.
Some logic serves a group of adjacent bitlines, such as the DRISA adder, and
the DRISA shifters and Fulcrum walkers move data across bitlines.
Fulcrum also places an addressless processing unit (ALPU) and a register file
in each subarray~\cite{lenjani2020fulcrum}, so one design can combine several
of these hardware types.

\textbf{PIM hardware beyond the subarray.}
AiM, Aquabolt-XL, and BLIMP-V place processing units at the bank level or
above, outside the
subarrays~\cite{he2020newton,lee20221ynm,kim2024sk,kim2021aquabolt,devic2022pim}.
BankLevel likewise uses bank-resident operand buffers and integer ALUs, with
data transferred over the global data line (GDL) of the
bank~\cite{siddique2024architectural}.

\textbf{Subarray-level parallelism.}
Subarray-level parallelism (SALP) describes how many subarrays within a bank
can operate concurrently~\cite{kim2012case}.
A PIM bank can enable several subarrays, and subarray-level PIM hardware is
then replicated in each enabled subarray.
In an open-bitline array, adjacent subarrays share a sense-amplifier stripe
and cannot compute concurrently, so at most alternate subarrays, half of the
bank, can be PIM-enabled.

\textbf{Inconsistent area evaluation.}
Published area estimates differ in DRAM setup, estimation method, and
assumptions (Table~\ref{tab:audit}).
Each published die has its own organization, so each percentage has its own
denominator.
SIMDRAM, DRISA, and Fulcrum build on
CACTI~\cite{tarjan2006cacti,thoziyoor2008cacti,muralimanohar2009cacti}, whose
area models carry their own technology parameters.
DRISA adds synthesis for its adder~\cite{li2017drisa}, and Fulcrum synthesizes
its ALPU without public process-scaling factors~\cite{lenjani2020fulcrum}.
DRAM-AP and BankLevel report performance only~\cite{siddique2024architectural}.
AiM is a fabricated GDDR6 device~\cite{lee20221ynm}, and its processing units
occupy 18.8\% of the die photograph, which corresponds to 23\% added area
relative to the remaining 81.2\%.

\begin{table}[t]
\centering
\caption{Published setups and \name{} reconstruction.}
\label{tab:audit}
\footnotesize
\setlength{\tabcolsep}{1.5pt}
\resizebox{\columnwidth}{!}{%
\begin{tabular}{@{}lrrccl@{\hspace{4pt}}r@{\hspace{6pt}}r@{}}
\toprule
Design & Cap. & Rows\(\times\)BLs & PIM integration & SALP & Method & \llap{Published} & \name{} \\
\midrule
SIMDRAM & -- & \(1024{\times}8192\) & row dec., DCC & -- & CACTI & \(<1\) & -- \\
ReDRAM & 1 Gb & \(1024{\times}256\) & per BL, row dec. & -- & circuits & 14 & -- \\
FlexiDRAM & -- & -- & per BL, row dec. & -- & circuits & -- & -- \\
DRAM-AP & 4 Gb & \(1024{\times}8192\) & per BL & half & -- & -- & 164--328 \\
DRISA NOR & 4 Gb & \(256{\times}2048\) & per BL & half & CACTI & 41 & 43--85 \\
DRISA Mixed & 4 Gb & \(256{\times}2048\) & per BL & half & CACTI & 67 & 123--245 \\
DRISA Adder & 4 Gb & \(256{\times}2048\) & per BL / per 8 BLs & half & CACTI+syn. & 117 & 98--195 \\
Fulcrum INT & 8 Gb & \(512{\times}8192\) & per BL, subarray & half & CACTI+syn. & 48--55 & 60--120 \\
Fulcrum INT+FP & 8 Gb & \(512{\times}8192\) & per BL, subarray & half & CACTI+syn. & 58--81 & 66--131 \\
BankLevel & 4 Gb & \(1024{\times}8192\) & bank & 1 & -- & -- & 0.9--1.8 \\
AiM & 4 Gb & \(1024{\times}8192\) & bank & 1 & die photo & \(^\ddagger\)23 & 0.42--0.85 \\
\bottomrule
\end{tabular}
}
\par\smallskip
\begin{minipage}{\columnwidth}
\scriptsize
Published and \name{} are die-level added area in percent, and a dash marks a value that is not reported or cannot be derived.
\name{} composes the PIM components on each listed setup, and each range spans \(n = 20\) to 40 (Section~\ref{sec:formula}).
Cap.: die capacity. Dec.: decoder. Syn.: synthesis. SALP: PIM-enabled subarrays per bank, alternate (half) or one (1). \(^\ddagger\)Inferred from the die photograph.
\end{minipage}
\end{table}

Some published setups are incomplete.
SIMDRAM's 65,536 lanes span an 8~kB logical row that can cover several
devices~\cite{hajinazar2021simdram}, so Table~\ref{tab:audit} assumes 8,192
bitlines per subarray.
SIMDRAM's 1, 4, and 16 enabled banks are bank-level parallelism, so its SALP
is left unspecified, as are ReDRAM's SALP and FlexiDRAM's shape and SALP.
The \name{} column evaluates each published setup rather than a common
baseline, which requires the bank and subarray counts, the number of enabled
subarrays, and the baseline die area.
Section~\ref{sec:results} compares these values with the published ones.

%% file: sections/03-methodology.tex
\section{Area Cost Modeling Framework}
\label{sec:method}

\begin{figure}[t]
\centering
\includegraphics[width=\columnwidth]{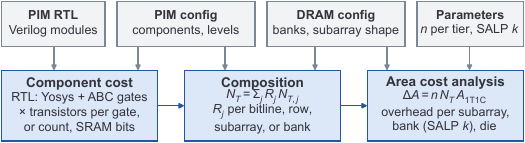}
\caption{\name{} flow. Each component's transistor count is obtained from Yosys and ABC gate mapping of its RTL, or from a schematic or SRAM count in the PIM config. Composition replicates each count at its level of the DRAM organization, and area cost analysis applies the factor \(n\) to report the overhead relative to the subarray, bank, and die.}
\label{fig:flow}
\end{figure}

\name{} estimates the added area of PIM components in three steps
(Figure~\ref{fig:flow}).
Component cost estimation gives the transistor total of each component,
hierarchical composition replicates these totals across the DRAM organization,
and area cost analysis converts the total to an overhead relative to a
subarray, bank, or die.
This structure decouples each component's cost from its replication.
Table~\ref{tab:params} lists the model parameters and baseline organization.
The implementation of \name{} is available at
\url{https://github.com/UVA-LavaLab/PIMeval-Area}.

\textbf{Component cost estimation.}
A PIM component is a replicable hardware unit that a PIM design adds to DRAM,
such as a per-bitline logic unit, an adder, or a 32-bit ALU.
For a component described in RTL, Yosys~\cite{wolf2016yosys} and
ABC~\cite{brayton2010abc} map the design to a gate set that we select, which
uses NAND and NOR instead of AND and OR for transistor efficiency.
The transistors per gate follow complementary CMOS or transmission-gate
circuits and are listed in Table~\ref{tab:params} with those of the
sequential cells and SRAM bits.
Without a timing constraint, the mapping gives one estimate per RTL
implementation.
Other components take their transistors from circuit schematics, such as the
VTC-SAs of ReDRAM and FlexiDRAM, the DRISA shifter, and the Fulcrum walkers,
or from the bits of SRAM buffers (Table~\ref{tab:components}).
SIMDRAM's decoder changes and DCC rows are excluded~\cite{hajinazar2021simdram},
so its zero overhead is a lower bound.
The factor \(n\), defined below, converts transistors to area in units of 1T1C
cells.

\begin{figure*}[t]
\centering
\includegraphics[width=\textwidth]{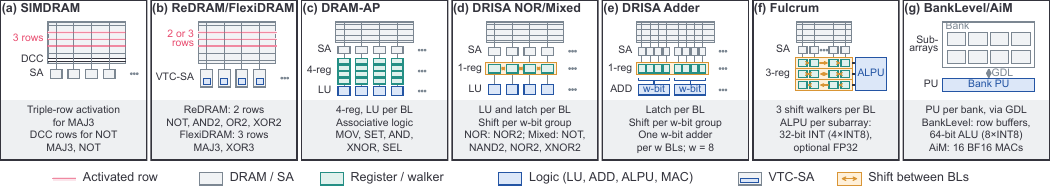}
\caption{Computational mechanisms and hardware organization of representative DRAM PIM architectures. The schematics highlight row-activation-based computation, VTC-based sense amplifiers, per-bitline registers and logic, shift-enabled register structures, bitline-group computation, a shared subarray-level ALPU, and bank-level processing units fed by the global data line (GDL). The diagrams are conceptual and show logical integration and replication on one bitline array and omit the open-bitline arrangement, mat partitioning (Figure~\ref{fig:hierarchy}), and physical layout. BL: bitline. SA: sense amplifier. VTC-SA: sense amplifier with logic based on its voltage transfer characteristic. LU: logic unit. REG: register. ALPU: addressless processing unit. PU: processing unit.}
\label{fig:architecture-organization}
\end{figure*}

\textbf{Hierarchical composition.}
Each PIM component is replicated at one level of the DRAM hierarchy
(Figure~\ref{fig:hierarchy}), per bitline, group of adjacent bitlines, row,
subarray, or bank.
The composed total is \(N_T = \sum_j R_j N_{T,j}\), where component~\(j\) has
\(R_j\) instances of \(N_{T,j}\) transistors each.
A design can mix levels, as Fulcrum does with per-bitline walkers and a
per-subarray ALPU (Figure~\ref{fig:architecture-organization}).
Beyond the subarray, subarray-level hardware is replicated in each of the
\(k\) PIM-enabled subarrays of a bank, bank-level hardware once per bank, and
both across the banks of the die.
A bank-level unit does not gain throughput from more subarrays, so its bank
performs like a SALP-1 design.
To compare it with subarray-level designs on one PIM-enabled subarray, we
attribute the whole unit to that subarray, while Equation~\eqref{eq:bank} still
includes it once per bank.
A different subarray shape also changes the number of subarrays, the local
peripherals, and the selection logic, which the composed totals omit.

The default baseline is a 4~Gb DDR4 x8 die with 16 banks of 32 subarrays, each
with 1,024 rows and 8,192 bitlines (Table~\ref{tab:params}).
Two configurable fractions are both set to 0.80, with the DRAM area breakdown
in CACTI~\cite{thoziyoor2008cacti} as a reference.
The fraction \(f_{\mathrm{cell|sub}}\) is the memory-cell share of the
subarray area, and \(f_{\mathrm{sub|die}}\) is the subarray share of the die
area.
Bank area is the sum of its subarray areas, so \(f_{\mathrm{sub|die}}\) covers
the bank and die periphery.

\textbf{Transistor-to-1T1C factor.}\label{sec:formula}
The added area is \(\Delta A = n N_T A_{\mathrm{1T1C}}\), where
\(A_{\mathrm{1T1C}}\) is the area of one baseline 1T1C cell.
The cell area is fixed by the DRAM process, but without public DRAM process
design kits (PDKs), the effective area of a logic transistor in that process
is unknown.
It includes device sizing and the surrounding space for routing, metal
layers, power distribution, and whitespace.
The factor \(n\) therefore expresses the effective area of one transistor in
units of 1T1C cells.
It grows with the peripheral-logic feature size relative to the cell
dimension~\cite{spessot2016optimized,spessot2018cost} and differs among
DRAM products and generations~\cite{spessot20201t,choe2021memory}.
We evaluate \(n = 20\), 30, and 40 as uncalibrated sensitivity scenarios, and
the default \(n = 30\) is informed by discussion with an industry expert.
An area estimate for a specific die requires \(n\) calibrated to its process.
Every design in a comparison shares one \(n\), and no separate routing or
whitespace term is added.
Changing a shared \(n\) scales all estimates by the same factor and preserves
their order, but this order need not match that of physical implementations.

\textbf{Two-tier option.}
For what-if analysis, \name{} can replace \(n N_T\) with
\(n_1 N_{T,1} + n_2 N_{T,2}\) for two tiers of logic.
Tier~1 comprises logic laid out next to the sense amplifiers, such as
per-bitline latches and gates and the DRISA adders, which can use dense custom
layout like the sense amplifiers themselves~\cite{marazzi2024hifi}.
Tier~2 comprises standard-cell logic outside the sense-amplifier region, at
subarray or bank level, such as the Fulcrum ALPU and all bank-level hardware.
If tier-2 logic is built in an older or coarser technology node, a larger \(n_2\)
scales its area.
Every result uses \(n_1 = n_2 = n\) unless stated otherwise, and
Section~\ref{sec:results} raises \(n_2\) for tier-2 logic.

\textbf{Subarray and bank overhead.}
For a subarray of \(N_{\mathrm{cells,sub}}\) cells, the overhead of the logic
attached to it is
\begin{equation}
\Delta A_{\mathrm{sub}} / A_{\mathrm{sub}}
  = n N_{T,\mathrm{sub}} f_{\mathrm{cell|sub}} / N_{\mathrm{cells,sub}}.
\label{eq:sa}
\end{equation}
With \(k\) PIM-enabled subarrays (SALP-\(k\)), the bank overhead is
\begin{equation}
\frac{\Delta A_{\mathrm{bank}}}{A_{\mathrm{bank}}}
  = \frac{n \, (k \, N_{T,\mathrm{sub}} + N_{T,\mathrm{bank}}) \,
    f_{\mathrm{cell|sub}}}{N_{\mathrm{cells,bank}}},
\label{eq:bank}
\end{equation}
where \(N_{T,\mathrm{bank}}\) is the transistor total of the units shared by the
whole bank.
When every bank carries the hardware, the die overhead is
Equation~\eqref{eq:bank} times \(f_{\mathrm{sub|die}}\), which we use only for
the published setups of Table~\ref{tab:audit}.
The case studies use Equation~\eqref{eq:sa} for the cost of one equipped
subarray and Equation~\eqref{eq:bank} for SALP.

\begin{table}[t]
\centering
\caption{\name{} model parameters and baseline organization.}
\label{tab:params}
\scriptsize
\setlength{\tabcolsep}{2.4pt}
\begin{tabular*}{\columnwidth}{@{\extracolsep{\fill}}lll@{}}
\toprule
Group & Parameter & Value \\
\midrule
\multirow{3}{*}{\begin{tabular}{@{}l@{}}Component\\cost in equiv.\\transistors\end{tabular}}
 & Logic gate & NOT 2, NAND/NOR 4, MUX 6, XOR/XNOR 8 \\
 & Sequential & Latch 8, DFF 12, with enable 18, with enable \& reset 24 \\
 & SRAM bit & 6 for 1RW, 10 for 2R1W \\
\midrule
\multirow{5}{*}{Composition}
 & Subarray & Baseline: 1,024 rows \(\times\) 8,192 bitlines \\
 & Bank and die & Baseline: 32 subarrays per bank, 16 banks, 4~Gb \\
 & SALP & \(k = 1\), swept to \(k \le 16\) in an open-bitline bank \\
 & \(f_{\mathrm{cell|sub}}\) & Memory-cell area fraction within a subarray: 0.80 \\
 & \(f_{\mathrm{sub|die}}\) & Subarray area fraction within a die: 0.80, die level only \\
\midrule
\multirow{3}{*}{\begin{tabular}{@{}l@{}}Area cost\\analysis\end{tabular}}
 & \(n\) & Transistor area in 1T1C cell units: 20, 30 (default), 40 \\
 & \(n_1\), \(n_2\) & Tier-1 and tier-2 values of \(n\): \(n_1 = n_2 = n\) \\
 & Tier & 1: per bitline, row, or BL group. 2: per subarray or bank \\
\bottomrule
\end{tabular*}
\par\smallskip
\begin{minipage}{\columnwidth}
\scriptsize
The fractions \(f_{\mathrm{cell|sub}}\) and \(f_{\mathrm{sub|die}}\) are assumed.
\end{minipage}
\end{table}

\begin{table*}[t]
\centering
\caption{Area model inputs per architecture: PIM components, transistor counts, and the resulting overheads at \(n = 30\).}
\label{tab:components}
\footnotesize
\setlength{\tabcolsep}{3pt}
\resizebox{\textwidth}{!}{%
\begin{tabular}{@{}l>{\raggedright\arraybackslash}p{0.575\textwidth}>{\raggedright\arraybackslash}p{0.25\textwidth}rrr@{}}
\toprule
Design & Modeled PIM components by replication level & Assumptions & \(N_T\) & Subarray & Bank \\
\midrule
SIMDRAM & Per subarray: row-decoder change and DCC rows, 0\(^\dagger\) & Decoder and DCC area uncounted & 0 & 0\% & 0\% \\
ReDRAM & Per BL: VTC-SA 30\(^\dagger\). Per subarray: row-decoder feature 2\(^\dagger\) \(\times\) 8 & VTC-SA pitch-matched & 245,776 & 70.3\% & 2.20\% \\
FlexiDRAM & Per BL: VTC-SA 16\(^\dagger\). Per subarray: row-decoder feature 2\(^\dagger\) \(\times\) 5 & VTC-SA pitch-matched & 131,082 & 37.5\% & 1.17\% \\
DRAM-AP & Per BL: logic unit 262: four 1-bit registers 48, addressing and logic 214 & 12-T flip-flops & 2,146,304 & 614.1\% & 19.19\% \\
DRISA NOR & Per BL: NOR unit with latch 12, shifter 5\(^\dagger\) & 8-T latch, 5-T pass-transistor shifter & 139,264 & 39.8\% & 1.25\% \\
DRISA Mixed & Per BL: mixed unit with latch 44, shifter 5\(^\dagger\) & As DRISA NOR & 401,408 & 114.8\% & 3.59\% \\
DRISA Adder & Per BL: latch 8\(^\dagger\), shifter 5\(^\dagger\). Per 8 BLs: 8-bit adder 208 \(\times\) 1,024 & As DRISA NOR, adder width 8 & 319,488 & 91.4\% & 2.86\% \\
Fulcrum INT & Per BL: three walkers, registers 36\(^\dagger\), shift paths 9\(^\dagger\). Per subarray: ALPU with bitwise unit 640, 32-bit adder 1,082, 32-bit multiplier 16,848 (32-bit product), register file 6,658 & 12-T walker flip-flop, 3-T shift path, one ALPU per active subarray & 393,868 & 112.7\% & 3.52\% \\
Fulcrum INT+FP & As Fulcrum INT, and the ALPU adds an FP32 adder 14,332 and multiplier 21,968 & Area only, no latency & 430,168 & 123.1\% & 3.85\% \\
BankLevel & Per bank: three row-wide operand buffers (3 SRAM bits \(\times\) 8,192 columns), 2 \(\times\) (bitwise unit 640, 32-bit adder 1,082, 32-bit multiplier 16,848), and register file 6,658 & Reconstructed, buffers 77\% of \(N_T\) & 191,254 & \llap{(}54.7\%\rlap{)} & 1.71\% \\
AiM & Per bank: BF16 multiplier 2,672 \(\times\) 16, exponent comparator 4,578, mantissa shifter 1,472 \(\times\) 16, adder tree 11,386, accumulator 3,562, and global buffer 512 SRAM bits & Undisclosed hardware uncounted & 88,902 & \llap{(}25.4\%\rlap{)} & 0.79\% \\
\bottomrule
\end{tabular}%
}
\par\smallskip
\begin{minipage}{\textwidth}
\scriptsize
Counts are transistors per instance from the Yosys and ABC count of the RTL, except schematic counts marked \(^\dagger\).
SRAM bits are 1RW.
The level of each unit sets its tier (Table~\ref{tab:params}), and control logic is not counted for any design.
\(N_T\) is the total for one active \(1{,}024 \times 8{,}192\) subarray, or for one bank when every unit is bank-level.
Overheads use the default values of Table~\ref{tab:params}. Parenthesized subarray values attribute the entire bank-level unit to one subarray.
\end{minipage}
\end{table*}

%% file: sections/04-results.tex
\section{Evaluation}
\label{sec:results}

\textbf{INT8 latency model.}
\name{} estimates area only.
To explore area--performance trade-offs, we pair it with a separate INT8
latency model (Table~\ref{tab:perf-model}).
Both models take the same design, subarray shape, and number of PIM-enabled
subarrays~\(k\).
We use INT8 vector addition (ADD) and multiplication (MUL) as representative
kernels, and
each operation keeps the low 8 bits of each result, which are the same for
signed and unsigned operands.
These kernels illustrate the capabilities of the model, so we do not evaluate
floating-point formats or full benchmarks here.
Other formats would follow the same method, with optimized microprograms for
the hardware operators of each design, such as multi-row activations,
bit-level Boolean operations, or bit-parallel ALU operations.
The model covers only the vector computation, with operands already in the
native layout of each design, in the computing subarray or, for BankLevel, in
its bank.
Host-PIM data transfers, refresh, and layout conversion, including the area and
latency of transposition for V-layout designs, are excluded, and the temporary
rows reserved for computation are not subtracted from capacity.

\begin{figure}[t]
\centering
\includegraphics[width=\columnwidth]{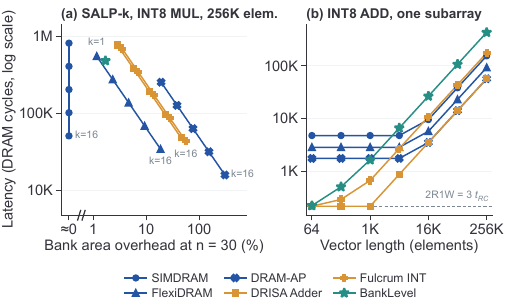}
\caption{SALP and vector-length scaling of representative PIM designs. (a) INT8 MUL latency for 262,144 elements versus bank area overhead (Equation~\eqref{eq:bank}, \(n = 30\)) as SALP-\(k\) grows from 1 to 16, the open-bitline limit of alternate subarrays. SIMDRAM's zero counted area is a lower bound, drawn at \(\approx\)0. BankLevel is a single point. (b) INT8 ADD latency versus vector length on one subarray, with the two-read, one-write floor of \(3\,t_{RC}\).}
\label{fig:scaling}
\end{figure}

V-layout designs store each element along one bitline, so one
batch fills the 8,192 bitlines of a
subarray~\cite{hajinazar2021simdram,guo2025pimsynth}.
H-layout designs store the 8 bits of an element on adjacent bitlines, so one
batch holds 1,024 elements~\cite{li2017drisa,lenjani2020fulcrum} and 8,192
elements take eight batches.
A design processes a batch of \(\lambda_i\) elements in \(L_i\) cycles, so
\(N\) elements on \(k\) PIM-enabled subarrays take
\setlength{\abovedisplayskip}{3pt plus 1pt}%
\setlength{\belowdisplayskip}{3pt plus 1pt}%
\setlength{\abovedisplayshortskip}{1pt plus 1pt}%
\setlength{\belowdisplayshortskip}{3pt plus 1pt}%
\begin{equation}
T_i(N, k) = \lceil N / (\lambda_i k) \rceil \, L_i.
\label{eq:latency}
\end{equation}
Equation~\eqref{eq:latency} is exact for the micro-op designs, which run the
same microprogram on a partial batch, but it is an upper bound for Fulcrum INT
and BankLevel, which skip absent elements in a partial row
(Table~\ref{tab:perf-model}, Figure~\ref{fig:scaling}(b)).
For a fair comparison, the Pareto analysis uses 8,192-element vectors, which
fully utilize every design.

We manually developed optimized INT8 ADD and MUL microprograms for the micro-op designs
and behavioral models for Fulcrum INT and BankLevel, using the hardware
capabilities of each design.
The SIMDRAM microprograms partly reuse open-source programs from
MIMDRAM~\cite{oliveira2024mimdram}, and the DRAM-AP microprograms are derived
from Siddique et al.~\cite{siddique2024architectural} and
PIMsynth~\cite{guo2025pimsynth}.
DRISA NOR and DRISA Mixed add the bits of each H-layout element with the
Kogge-Stone parallel-prefix algorithm~\cite{kogge1973parallel}.
The micro-op programs run on the PIMeval simulator and are cross-checked
against its command
statistics~\cite{siddique2024architectural}.
Because PIMeval does not model per-element ALU processing, separate behavioral
models simulate the execution sequences of Fulcrum INT and BankLevel.
All microprograms and behavioral models were exhaustively verified on the low
8 bits of every result over all 65,536 operand pairs.
For reproducibility, Table~\ref{tab:perf-model} lists the micro-op counts, the
batch latencies in DRAM cycles, and typical DDR4-3200 timing
parameters~\cite{li2020dramsim3,siddique2024architectural}.

The execution model assumes that each row command, including a multi-row
activation, takes one \(t_{RC}\), which may be slightly optimistic.
Logic operations attached to the sense amplifiers take a configurable
latency, one \(t_{CCD\_S}\) each here, and overlap the adjacent row reads and
writes, so only row commands determine
the DRAM-AP and DRISA latencies.
ReDRAM, FlexiDRAM, and DRISA use the RowClone~\cite{seshadri2013rowclone}
support that their publications
report~\cite{angizi2019redram,zhou2022flexidram,li2017drisa}.
For Fulcrum INT and BankLevel, an ALU ADD takes 2 cycles and a MUL takes 10,
following Fulcrum's ALPU timing~\cite{lenjani2020fulcrum}.
Fulcrum's walker shifts are assumed to overlap ALPU execution.
Fulcrum INT distributes a vector across the \(k\) subarrays, whereas BankLevel
has one unit per bank, so its latency does not depend on \(k\).
Both behavioral models exclude command issue, and BankLevel also excludes CAS
latency and write recovery.
The comparison excludes AiM's BF16 pipeline and the area-only Fulcrum INT+FP
variant.

\begin{table*}[t]
\centering
\caption{INT8 ADD and MUL latency model per architecture.}
\label{tab:perf-model}
\scriptsize
\setlength{\tabcolsep}{2.2pt}
\resizebox{\textwidth}{!}{%
\begin{tabular}{@{}llrlr@{\hspace{6pt}}r@{\hspace{7pt}}rr@{\hspace{7pt}}>{\raggedright\arraybackslash}p{79.6mm}@{}}
\toprule
& & Batch & & \multicolumn{2}{c}{Micro-op count \(r\)} & \multicolumn{2}{c}{Batch latency \(L_i\)} & \\
\cmidrule(lr){5-6}\cmidrule(lr){7-8}
Design & Layout & size \(\lambda_i\) & Micro-ops & ADD & MUL & ADD & MUL & Latency assumptions \\
\midrule
SIMDRAM & V & 8,192 & AP\,+\,AAP & 16+49 & 84+263 & 4,810 & 25,678 & One \(t_{RC}\) per AP or AAP. RowClone source or destination may be multi-row \\
ReDRAM & V & 8,192 & VTC-DRA\,+\,RowClone & 34+16 & 136+96 & 3,700 & 17,168 & One \(t_{RC}\) per VTC-DRA or RowClone \\
FlexiDRAM & V & 8,192 & VTC-TRA\,+\,RowClone & 15+24 & 85+149 & 2,886 & 17,316 & One \(t_{RC}\) per VTC-TRA or RowClone \\
DRAM-AP & V & 8,192 & R/W\,+\,(L) & 24+(25) & 108+(136) & 1,776 & 7,992 & One \(t_{RC}\) per R/W. L overlaps the adjacent R/W, up to 18 (\(t_{RC}/t_{CCD\_S}\)) \\
DRISA NOR & H & 1,024 & R/W\,+\,(L)\,+\,TRA & 19+(40)+3 & 130+(317)+19 & 1,628 & 11,026 & One \(t_{RC}\) per R/W or TRA, with RowClone support. L overlaps the R/W, up to 13 (\(t_{RAS}/t_{CCD\_S}\)) \\
DRISA Mixed & H & 1,024 & R/W\,+\,(L)\,+\,TRA & 14+(33)+0 & 71+(240)+0 & 1,036 & 5,254 & As DRISA NOR \\
DRISA Adder & H & 1,024 & R/W\,+\,(L)\,+\,TRA & 3+(2)+0 & 33+(103)+8 & 222 & 3,034 & As DRISA NOR \\
Fulcrum INT & H & 1,024 & Behavioral & --- & --- & 682 & 2,730 & ALPU operands ready after \(t_{RC} + t_{RCD}\). 4 lanes, 2 cycles per ADD and 10 per MUL. One row write. Walker shifts hidden \\
BankLevel & Bank & 1,024 & Behavioral & --- & --- & 1,668 & 1,896 & 128-bit GDL per \(t_{CCD\_L}\); 8-lane ALU, 2 cycles per ADD and 10 per MUL, overlaps the second read and write \\
\midrule
Timing & \multicolumn{8}{l@{}}{DDR4-3200, \(t_{CK} = 0.625\)~ns. \(t_{RC} = 74\), \(t_{RCD} = t_{RP} = 22\), \(t_{RAS} = 52\), \(t_{CCD\_S} = 4\), and \(t_{CCD\_L} = 8\) cycles} \\
\bottomrule
\end{tabular}%
}
\par\smallskip
\begin{minipage}{\textwidth}
\scriptsize
Batch latency \(L_i\) is in DRAM cycles, and MUL keeps the low 8 bits of the product.
Micro-op designs take \(L_i = r\,t_{RC}\) per batch of \(\lambda_i\) elements, where \(r\) counts AP and AAP commands, dual- and triple-row activations (DRA, TRA), RowClones, and row reads and writes (R/W).
Logic operations (L, in parentheses) are DRAM-AP's register operations and DRISA's sense-amplifier latch, logic, and shift operations, and each takes one \(t_{CCD\_S}\). For both designs, the longest sequence overlapping one R/W (2 for DRAM-AP, 12 for DRISA) stays within the overlap limit, so the runtime of logic operations is not counted in \(L_i\).
For Fulcrum INT and BankLevel, \(L_i\) is the behavioral latency of one full row. Rows run one after another, and a partial row of \(e\) elements runs \(\lceil e/4 \rceil\) ALPU operations, or \(\lceil e/16 \rceil\) GDL transfers and \(\lceil e/8 \rceil\) ALU operations.
\end{minipage}
\end{table*}

\textbf{Modeled PIM components.}
Table~\ref{tab:components} lists the PIM components that we model for each
design, with their transistors per instance and replication levels
(Section~\ref{sec:method}).
We follow the hardware described in each original publication, and further
optimization of the hardware, design parameters, or performance bottlenecks
of each design is beyond the scope of this paper.
The model omits control logic, the effects of the added hardware on existing
DRAM structures, and components that we consider minor.
Some publications provide insufficient implementation detail for these parts,
and the first-order comparison focuses on the dominant components, although
\name{} can model such details when they are available.

\textbf{Transistor-count proxy.}
To test whether transistor count supports relative comparison of digital
blocks, we compare Yosys transistor estimates with Design Compiler area
estimates in a 14~nm library~\cite{dc} for 25 blocks.
The blocks comprise the RTL components of DRISA, Fulcrum, BankLevel, and AiM
in Table~\ref{tab:components}, a latch, a flip-flop, and integer adders and
multipliers from 8 to 32 bits.
The Design Compiler estimate includes standard-cell area and a pre-placement
interconnect estimate.
The Spearman rank correlation between transistor count and area is 0.990 at
0.5~GHz and 0.995 at 1~GHz.
Under leave-one-out cross-validation, an area predictor directly proportional
to transistor count has a median absolute relative error of 19\% at both
targets but maximum errors of 49\% and 63\%.
At 1~GHz, area per transistor varies by a factor of 2.6 across the blocks.
These results support transistor count for relative comparison within this
library, not for precise block-area prediction.
They do not validate \(n\), \(f_{\mathrm{cell|sub}}\), or physical integration
into DRAM.

\begin{figure}[t]
\centering
\includegraphics[width=\columnwidth]{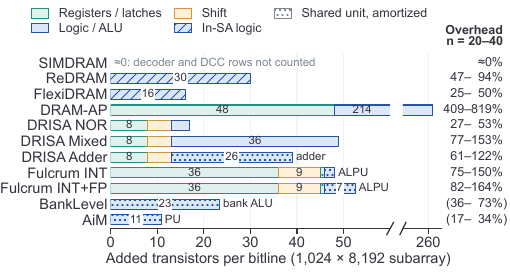}
\caption{Added transistors per bitline for one fully functional \(1{,}024 \times 8{,}192\) active PIM subarray, by function. Overhead is the subarray-level value from Equation~\eqref{eq:sa} at \(f_{\mathrm{cell|sub}} = 0.80\), without SALP scaling. Dotted segments are shared units (one DRISA adder per 8 bitlines, one Fulcrum ALPU per subarray, and one BankLevel unit or AiM PU per bank) amortized over the bitlines they serve. Parenthesized overheads of BankLevel and AiM attribute the entire bank-level unit to one subarray. Over a 32-subarray bank, the overhead is 1.14--2.28\% for BankLevel and 0.53--1.06\% for AiM. Row-decoder changes (\(<\)0.01 per bitline) are omitted.}
\label{fig:breakdown}
\end{figure}

\textbf{Common-baseline area comparison.}
Figure~\ref{fig:breakdown} places every architecture of
Figure~\ref{fig:architecture-organization} on a common active subarray of
1,024 rows by 8,192 bitlines, with the same \(n\) for both tiers.

In Fulcrum INT, the three walkers account for 45 of the 48 transistors per
bitline.
The ALPU has 25,228 transistors, but one ALPU serves the entire subarray and the amortized cost 
is only about 3 transistors per bitline, so walkers' per-bitline replication makes them
the dominant cost.
DRAM-AP devotes 214 of its 262 transistors per bitline to register addressing
and logic operations.
This unit is small as a logic block, but replication across 8,192 bitlines
yields 2.15 million transistors per subarray, the largest overhead in
Figure~\ref{fig:breakdown}.
At \(n = 20\), DRISA NOR's 17 transistors per bitline give 106\% overhead on
its published 256-row shape but 27\% on the common 1,024-row subarray.
For per-bitline hardware, overhead scales inversely with the row count,
so the same hardware appears four times as costly on the published shape.

\textbf{Published-setup reassessment.}
The last two columns of Table~\ref{tab:audit} compare our die-level estimates
on each published setup with the published values.
This comparison is a reassessment within a common framework rather than a validation, because the
published values come from different estimation methods and technology
processes, and some designs do not specify their area results or parts of
their setups.
For DRISA NOR, DRISA Adder, and both Fulcrum variants, the published value
lies within or slightly below our range for \(n = 20\) to 40.
Our estimate exceeds the published DRISA Mixed value by 1.8 times at
\(n = 20\) and is more than an order of magnitude below the published AiM
value.
AiM uses 1y~nm cells~\cite{lee20221ynm}, and its designers indicated to us
that its peripheral logic uses a technology node of about 50~nm.
Its hardware beyond the key computing units and buffers is also not disclosed
and is therefore not counted.
A larger \(n_2\) can represent the older peripheral node
(Table~\ref{tab:tier2}), but determining its value is beyond this work, and we
keep AiM only as a reference point.
These differences motivate comparisons under a shared \(n\).

\begin{figure}[t]
\centering
\includegraphics[width=\columnwidth]{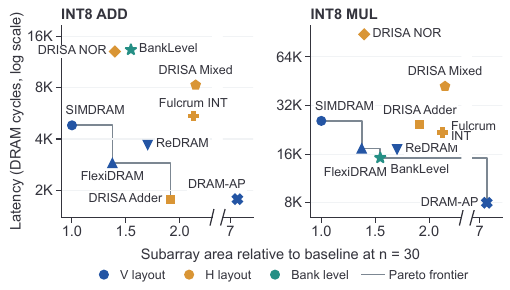}
\caption{INT8 ADD and MUL latency for 8,192 elements versus subarray area relative to the baseline, on one \(1{,}024 \times 8{,}192\) active PIM subarray at \(n = 30\). Lower left is better. Each marker shape denotes one design, and the BankLevel unit is attributed to one subarray. The 8,192 elements fully utilize every design, including the V-layout designs. H-layout designs excel at short vectors. With 1,024 elements, the H-layout and BankLevel designs would run 8 times faster, three gridlines lower in the figure, whereas the V-layout latencies are unchanged (Figure~\ref{fig:scaling}(b)).}
\label{fig:area-performance}
\end{figure}

\textbf{Area--performance design space.}
In order to illustrate how \name{} enables area-performance tradeoffs in design space exploration, Figure~\ref{fig:area-performance} plots the latency of one INT8 addition or
multiplication over 8,192 elements, from Equation~\eqref{eq:latency}, against
the relative area at \(n = 30\) on the common subarray of
Figure~\ref{fig:breakdown}.
Because SIMDRAM's area is a lower bound, its points may lie farther right.

With 8,192 elements, one batch fills the bitlines of a V-layout design,
whereas an H-layout design runs eight batches, so V-layout designs are faster
than H-layout designs in most pairs.
The exceptions are DRISA Adder for addition and, %against SIMDRAM, 
DRISA Adder
and Fulcrum INT for multiplication.
DRAM-AP's per-bitline registers reduce row reads and writes in its bit-serial
microprograms and give the lowest multiplication latency, but their 614\%
added-area overhead makes the equipped subarray 7.14 times the baseline area.
SIMDRAM, ReDRAM, and FlexiDRAM compute in place through multi-row
activations, and SIMDRAM adds little or no logic.
FlexiDRAM lies on the frontier for both operations with 37.5\% added area.
DRISA Adder's dedicated 8-bit adder, one per eight bitlines, matches DRAM-AP's
addition latency with an amortized 39 rather than 262 transistors per bitline.
Its shift-and-add multiplication, however, needs 41 row commands per batch
instead of 3, which makes it 3.0 times slower than DRAM-AP.
BankLevel's 8-lane ALU multiplies eight elements every 10 cycles, so its
multiplication latency is only 1.14 times its addition latency, compared with
4.5 to 6.0 times for the V-layout designs.
BankLevel lies on the multiplication frontier, at 1.55 times the
baseline area and 1.90 times DRAM-AP's latency because operands traverse the
GDL.

\textbf{SALP and vector length.}
Workloads have different vector lengths, and PIM processes vectors with
replicated computing units.
A vector longer than the parallelism of one subarray can be distributed
across PIM banks, across the PIM-enabled subarrays of a bank through SALP, or
over multiple passes within one subarray.
Figure~\ref{fig:scaling}(a) evaluates ideal SALP scaling on a bank baseline.
For subarray-level designs, doubling \(k\) doubles the replicated hardware and
halves latency when the vector fills all enabled subarrays.
SALP therefore exchanges added area for latency without changing their
product for a given design.
The area of the SALP mechanism itself is insignificant~\cite{kim2012case} and
is not counted.
This scaling favors designs with little added area.
SIMDRAM's counted overhead stays zero at every \(k\), although it is a lower
bound.
For a similar added area of about 19\% of the bank, FlexiDRAM equips 16
subarrays (18.8\%), whereas DRAM-AP equips only one (19.2\%), so FlexiDRAM is
7.4 times faster in multiplication.
Table~\ref{tab:tier2} separately shows that increasing \(n_2\) affects area in
proportion to the tier-2 share.
BankLevel and AiM are entirely tier~2, whereas tier-1 walkers dominate
Fulcrum.

\begin{table}[t]
\centering
\caption{Bank overhead versus the tier-2 factor \(n_2\) at \(n_1 = 30\).}
\label{tab:tier2}
\footnotesize
\setlength{\tabcolsep}{4pt}
\begin{tabular}{@{}lrrrr@{}}
\toprule
Design & Tier-2 share & \(n_2 = 30\) & 60 & 120 \\
\midrule
Fulcrum INT, \(k = 1\) & 6\% & 3.52\% & 3.75\% & 4.20\% \\
Fulcrum INT, \(k = 16\) & 6\% & 56.3\% & 60.0\% & 67.2\% \\
BankLevel & 100\% & 1.71\% & 3.42\% & 6.84\% \\
AiM & 100\% & 0.79\% & 1.59\% & 3.18\% \\
\bottomrule
\end{tabular}
\end{table}

Figure~\ref{fig:scaling}(b) shows how vector length changes utilization on
one subarray.
At 1,024 elements, DRISA Adder is 8 times faster than DRAM-AP because one row
fills its H-layout lanes while \mbox{DRAM-AP} underutilizes its V-layout lanes.
For any vector shorter than 8,192 elements, DRISA Adder adds faster than every
V-layout design.
Fulcrum INT and BankLevel instead serialize elements on shared ALUs, so
latency grows within a row after a fixed two-read, one-write floor.
As vectors grow, V-layout designs fill their bitline lanes while the shared
ALUs become throughput bottlenecks.
\mbox{H-layout} designs can therefore have an advantage when a vector needs fewer
than the eight batches that 8,192 elements require.

%% file: sections/05-discussion.tex
\section{Limitations}
\label{sec:discussion}

\name{} uses transistor count as a proxy for area cost.
It does not model many physical details of DRAM, such as pitch matching,
metal layers and routing congestion, process differences, timing constraints,
transistor sizing for different drive strengths, and power consumption.
These details enter only in aggregate through the transistor-to-1T1C factor
\(n\), which takes the same value for all designs in each scenario.
\name{} therefore cannot guarantee that its estimates reflect these details or
that the area ordering of designs is preserved once they are considered, and it
does not support what-if analysis of physical design choices.
For example, in the commodity chips examined by HiFi-DRAM, mats lack space for
DCC bitlines, and adding one DCC row would double the mat
area~\cite{marazzi2024hifi}.
ECC support is also not considered.
If a PIM design must check or correct operands and regenerate check bits after
every PIM operation, the ECC circuits and data movement could add substantial
area and become a latency bottleneck.

%% file: sections/99-conclusion.tex
\section{Conclusions}
\label{sec:conclusion}

\name{} is a first-order area cost-modeling framework that enables architectural
design space exploration of DRAM PIM architectures.
It makes component cost, hierarchical replication, and the transistor-to-1T1C
factor \(n\) explicit, so that the area estimates of different designs can be
compared under shared assumptions.
Paired with an INT8 latency model, \name{} places representative designs in a
common area--performance design space.
In the evaluated configurations, subarray shape alone changes the relative
overhead of the same per-bitline hardware fourfold, and per-bitline
replication dominates the cost of designs such as DRAM-AP and Fulcrum INT.
DRAM-AP's per-bitline registers give the lowest multiplication latency at a
high area cost, whereas BankLevel shares its logic across the bank and trades
higher latency for a smaller area.
SALP favors designs with little added area, and H-layout designs can have an
advantage for short vectors.
Absolute die-area claims require a process-calibrated \(n\) and layout
evidence.